\documentclass[11pt,letterpaper]{article}
\usepackage[margin=0.88in,headheight=15pt]{geometry}
\usepackage[T1]{fontenc}
\usepackage{placeins,capt-of}
\usepackage{lmodern,microtype,amsmath,amssymb,mathtools,bm}
\usepackage{booktabs,longtable,tabularx,array,graphicx,enumitem,xcolor,fancyhdr}
\usepackage[colorlinks=true,linkcolor=blue!45!black,citecolor=blue!45!black,urlcolor=blue!45!black]{hyperref}
\hypersetup{pdftitle={Constructive Tree-Level Amplitudes in Massive QED},pdfauthor={Neil Christensen and Nicholas Majestic}}
\setlist{itemsep=2pt,topsep=4pt}\allowdisplaybreaks
\numberwithin{equation}{section}
\newcommand{\ang}[1]{\langle #1\rangle}\newcommand{\M}{\mathcal M}
\newcommand{\phys}{\mathrm{phys}}\newcommand{\spur}{\mathrm{spur}}

\newcolumntype{Y}{>{\raggedright\arraybackslash}X}
\title{Constructive Tree-Level Amplitudes in Massive QED}
\author{Neil Christensen\thanks{Corresponding author: \href{mailto:nchris3@ilstu.edu}{\nolinkurl{nchris3@ilstu.edu}}}\enspace{} and Nicholas Majestic\\[4pt]
\small Department of Physics, Illinois State University\\
\small Normal, IL 61790, USA}
\date{\today}

\begin{document}\maketitle
\begin{abstract}
We construct all tree-level amplitudes in massive QED with one electron species from
four through nine points. The 18 combinations of charged-pair and photon
counts give 333 labeled photon-helicity assignments, with the fermion spins
left explicit. We give selected amplitudes
in spinor products and the complete set in two HEPCAT model files. For one
electron--positron pair and any number of positive-helicity photons, we
propose a physical-pole-only recursion that groups photons in pairs and a
permutation sum with spurious poles. The largest relative difference in 13.4 million signed comparisons with Feynman diagrams is $4.63\times10^{-9}$. We check spin sums against MadGraph and CalcHEP, measure their evaluation cost for each pole form, and study cancellations near a spurious pole.

\end{abstract}

\section{Introduction}

When an internal particle goes on shell, the amplitude can have a pole.
The coefficient of the pole is the product of the lower-point amplitudes
on its two sides, summed over the spin states of the internal particle.
The challenge is to build a single expression that gives the correct amplitude
away from the poles and the correct coefficient at each pole. This already
matters for four massive fermions exchanging a photon
\cite{Challenges,LaiLiuTerning,NiMassInsertion}. Here we construct and test the
tree-level amplitudes for a single electron species, retaining the mass and both spin
states of every external fermion. We include every nonzero process from four
through nine points, with one to four electron--positron pairs and every photon
helicity. The reader can obtain any of the amplitudes from the HEPCAT models
as described below.

Compact spinor amplitudes are familiar in massless gauge theory
\cite{KleissStirling,XuZhangChang,ParkeTaylor,BerendsGiele,BCF,BCFW}.
In QED there are multiphoton recursions \cite{MahlonYan,BadgerHenn}.
For four massless fermions and positive-helicity photons, Eq.~(D.3) of
Ref.~\cite{BartschKampfPodivin} gives the four-fermion amplitude times one
soft factor per photon. For massive matter, one can
sum color-ordered quark amplitudes over gluon permutations to obtain photon
amplitudes \cite{Dittmaier,BadgerFermions,Ferrario,Rodrigo,SchwinnWeinzierlWard,SchwinnWeinzierlBorn,Ochirov,CampbellEllis}.
In particular, Ochirov and Skvortsov give equal-helicity amplitudes for one
massive pair of arbitrary spin \cite{OchirovSkvortsov}, and Lazopoulos, Ochirov
and Shi treat two massive quark pairs with an arbitrary consecutive block
of equal-helicity gluons \cite{LazopoulosOchirovShi}. Second-order fermion and
worldline methods also give general representations
\cite{MorganSecondOrder,ChalmersSiegel,WorldlineOffShell,WorldlineOnShell}.
We give the physical-pole-only and spurious-pole forms in the same
massive-spin conventions, including the interference of identical fermions. We test the
two forms separately and compare their numerical behavior.

\subsection{Construction and conventions}

We use the constructive three-point amplitudes of Ref.~\cite{CSMVertices} and
the massive spinors of Ref.~\cite{AHH}, with the conventions used for
decays, perturbative unitarity and four-point amplitudes in
Refs.~\cite{CSMDecays,CSMUnitarity,CSMFourPoint}. HEPCAT starts from
constructive diagrams and matches their residues to products of complete
lower-point amplitudes. It keeps the terms set aside when a numerator is
simplified on an internal mass shell. These terms can contribute away from
that pole. We contract the intermediate spin indices before substituting the
sum of external momenta. If the resulting expression misses a residue, we
form candidate corrections from the terms set aside on shell and from the
lower-point products. We assign each correction an unknown coefficient, solve
the linear equations from all the channels together, and check the result
at independent points on each pole. We used this procedure to construct the
full set of amplitudes with four to six external particles. The time and memory
required by this general procedure made a complete survey beyond six points
impractical.

For all 18 families through nine points, we constructed the amplitudes by
sewing lower-point QED amplitudes directly. For example, we obtain the contribution
from an exchanged photon by putting that photon on shell, multiplying the
amplitudes at its two ends and summing its two helicities. We then restore
the photon propagator. We treat the photon-emission terms in the same way
when joining them to the four-fermion amplitude, and include the Fermi signs
from permutations of the charged particles. The resulting formulas contain
only external spinors. This procedure produced expressions that agreed with
those from the general algorithm at four, five and six points. A future HEPCAT
paper will describe both construction methods in detail \cite{HEPCAT}.

Several approaches use factorization limits or complex momentum shifts for
massive particles \cite{FactorizationLimits,WuZhuRecursion,ALTQED,ALT,ALTHigherSpin,OffShellContinuation}.
Chen, Liu and Mahbub choose each correction to preserve the previously matched
residues and use the large-shift behavior to establish when the amplitude is
complete \cite{ChenLiuMahbub}. HEPCAT's general procedure can impose
the residue equations together and use the fixed-angle high-energy behavior
as a further condition.

All momenta are incoming. We remove the common \(i\) from the matrix element
and write the charge as \(e\) and the electron mass as \(m\). Bold endpoints
denote massive spinors with their spin indices implicit. Thus
\(\ang{\mathbf1\mathbf2}=\ang{1^I2^J}\). For massless legs,
\(2p_i\cdot p_j=\ang{ij}[ji]\). Within a spinor chain the momentum labels
are read in order, for example \([3123]=[3|p_1p_2|3]\),
\(\langle514]=\langle5|p_1|4]\), and
\(\langle8(13)4]=\langle8|(p_1+p_3)|4]\). For photon and electron propagators we write, for example,
\[
 s_{ijk}=(p_i+p_j+p_k)^2,\qquad
 \tau_{13}=(p_1+p_3)^2-m^2,\qquad
 \tau_{145}=(p_1+p_4+p_5)^2-m^2 .
\]
In each case the subscript lists all momenta in the sum. In particular,
\(\tau_{13}=2p_1\cdot p_3\) for an electron on leg 1 and a photon on leg 3.
All internal propagators are off shell in the final expressions.

\subsection{Retrieving an amplitude}

The two HEPCAT model files \texttt{models/amps4.mdl} and \texttt{models/amps5.mdl}
contain the complete amplitudes. Model 4 uses physical poles only. Model 5
favors spurious poles, written as spinor products in the denominators where
reasonable. The spurious poles cancel in the full amplitude. The two forms
coincide for some processes, including the four- and eight-fermion examples
in Sec.~\ref{sec:identical-pairs}. To retrieve the
five-point amplitude for three positive-helicity photons in Mathematica,
start in the HEPCAT directory and evaluate
\begin{verbatim}
Get["source/HEPCAT.wl"]
model = ReadModel["models", 4];
RetreiveAmplitude[{"e", "E", "A.+", "A.+", "A.+"}, model]
\end{verbatim}
Here \texttt{e} is the electron and \texttt{E} the positron. Change 4 to 5
for the other pole choice and \texttt{A.+} to \texttt{A.-} for a negative
photon. In C++ the corresponding calls are
\begin{verbatim}
hepcat::model model("models", 4);
auto amp = model.retrieve_amplitude({"e", "E", "A.+", "A.+", "A.+"});
\end{verbatim}
Both return the stored amplitude, including its coupling, in the requested
external ordering. Each model contains 67 four- through nine-point
photon-helicity multisets in addition to the two cubic vertices.
Permuting the photon labels gives all 333 labeled assignments. The
\href{https://github.com/neilthec/hepcat/tree/QED-publication/examples}{\texttt{examples/} directory}
contains a Mathematica notebook and a C++ program. Both show how to retrieve
or construct amplitudes, validate them and export SPINAS code for use with
CalcHEP or MadGraph. We print selected expressions below. Section~\ref{sec:numerics} gives the signed and spin-summed checks and their coverage.

\section{One Electron--Positron Pair}\label{sec:examples}
We put the electron on leg 1 and the positron on leg 2. For two photons we find
\begin{align}
 \M(1_e,2_E,3^+,4^+)&=
 \frac{2e^2m\ang{\mathbf1\mathbf2}[34]^2}{\tau_{13}\tau_{14}},
 \label{eq:four-plus}\\
 \M(1_e,2_E,3^+,4^-)&=
 -\frac{2e^2\big([\mathbf13]\ang{\mathbf24}
             +[\mathbf23]\ang{\mathbf14}\big)[314\rangle}
             {\tau_{13}\tau_{14}} .
 \label{eq:four-mixed}
\end{align}
Both helicity choices have only the two electron poles. Parity exchanges
angle and square spinors and transforms the massive spin states. Together
with photon permutations it gives the remaining helicities. These results
agree with Eqs.~(30) and (31) of Ref.~\cite{CSMFourPoint} for an electron pair,
and with Eqs.~(12) and (13) of Ref.~\cite{Challenges} after matching
conventions. See also the four-point QED calculation in
Ref.~\cite{ALTQED}.

\subsection{Three positive-helicity photons}

Consider first the pole \(\tau_{23}=0\). The internal electron has momentum
\(p_2+p_3\). On one side of the pole is the three-point amplitude for emission
of photon 3. On the other is Eq.~\eqref{eq:four-plus} with photons 4 and 5.
Both lower-point amplitudes have an angle spinor on the internal line.
Contracting their spin indices gives a factor of \(m\), which cancels the
\(1/m\) in the three-point vertex. With the common \(i\) removed, their signed
product gives
\begin{equation}\label{eq:five-cut}
 \left.\tau_{23}\M_{+++}\right|_{\tau_{23}=0}
 =\frac{2\sqrt2 e^3 m\ang{\mathbf1\mathbf2}[45]^2}{\tau_{14}\tau_{15}}
   \frac{\langle q|p_2|3]}{\ang{q3}}
 =\frac{2\sqrt2 e^3 m\ang{\mathbf1\mathbf2}[45]^2[3123]}
        {\tau_{13}\tau_{14}\tau_{15}} .
\end{equation}
Choosing \(\langle q|=[3|p_1\) gives the last expression directly, since
\([3|p_1|3\rangle=\tau_{13}\). Only external spinors remain.

Permuting photon 3 with 4 or 5 gives the other two positron-side residues.
Restoring their propagators gives the following expression, which also has
the required residues at the three electron-side poles.
\begin{equation}\label{eq:five-physical}
\M^{\phys}_{+++}=
\frac{2\sqrt2e^3m\ang{\mathbf1\mathbf2}}{\tau_{13}\tau_{14}\tau_{15}}
\left(\frac{[45]^2[3123]}{\tau_{23}}+
\frac{[35]^2[4124]}{\tau_{24}}+
\frac{[34]^2[5125]}{\tau_{25}}\right).
\end{equation}
Each of the three terms selects a photon pair, which supplies the squared
bracket, and the remaining photon, which appears at both ends of the momentum
chain. The same three kinematic terms occur in the spin-\(\tfrac32\) result
of Chen, Liu and Mahbub, Eq.~(5.5), after relabeling and removing the common
coupling and massive-spin factors \cite{ChenLiuMahbub}.

A second form makes the same pair sum with spurious poles,
\begin{equation}\label{eq:five-spurious}
\M^{\spur}_{+++}=-2\sqrt2e^3m\ang{\mathbf1\mathbf2}
\sum_{\{a,b\}\subset\{3,4,5\}}
\frac{[ab]}{\ang{ab}\tau_{1c}}
\left(\frac{\langle a1c]}{\ang{ac}\tau_{2a}}
+\frac{\langle b1c]}{\ang{bc}\tau_{2b}}\right).
\end{equation}
Here \(c\) is the third photon. No photon pair can go on shell as an
intermediate particle in this process. The angle-bracket poles cancel when the photon orders are added.
Appendix~\ref{app:five-point-equality} proves that the two sums are identical
at general kinematics using momentum conservation and \(p_1^2=p_2^2\). The
spurious-pole expression also follows by specializing Eq.~(4.10) of Das and
Zeng to spin \(\tfrac12\) \cite{DasZeng}.

\subsection{Any number of positive-helicity photons}\label{sec:equal-general}

Ochirov and Skvortsov give the QED amplitude for one massive pair and any
number of positive-helicity photons in Eq.~(31) of Ref.~\cite{OchirovSkvortsov}.
Taking the spin to be \(\tfrac12\) gives the amplitude considered here.
We seek a spinor expression in which each photon permutation has only
electron propagator poles and all numerators are written in external spinors.
In Eq.~\eqref{eq:five-physical}, selecting photons 4 and 5 leaves the
factor \([3123]/\tau_{23}\) for photon 3. With four photons, selecting 3
and 4 suggests the product \([5125][6126]/(\tau_{25}\tau_{26})\) for the
two remaining photons. This product misses the electron pole at
\(\tau_{256}=0\). Its residue is fixed by two copies of
Eq.~\eqref{eq:four-plus}, one with photons 3 and 4 and one with 5 and 6,
\[
 \left.\tau_{256}\M_{++++}\right|_{\tau_{256}=0}
 =-\frac{4e^4m^3\ang{\mathbf1\mathbf2}[34]^2[56]^2}
         {\tau_{13}\tau_{14}\tau_{25}\tau_{26}} .
\]
The two lower amplitudes each supply one power of \(m\), and the internal
spin sum supplies the third. This gives the first correction proportional
to \(m^2\) inside the photon sum,
\begin{equation}\label{cat:six-plus-physical}
 \M^{\phys}_{++++}=
 \frac{e^4m\ang{\mathbf1\mathbf2}}{\tau_{13}\tau_{14}\tau_{15}\tau_{16}}
 \sum_{S_4}\frac{[34]^2}{\tau_{25}\tau_{26}}
 \left([5125][6126]-
 \frac{m^2[56]^2\tau_{15}\tau_{16}}{\tau_{256}}\right).
\end{equation}
Here and below \(\sum_{S_N}\) permutes all \(N\) photon labels everywhere
in the summand, without dividing by \(N!\). For the four photons in
Eq.~\eqref{cat:six-plus-physical}, there are \(\binom{4}{2}=6\) choices
for the unordered pair in the squared bracket. For example, the choice
\(\{3,4\}\) gives four identical terms from the orders
\((3,4,5,6)\), \((4,3,5,6)\), \((3,4,6,5)\) and \((4,3,6,5)\).
Adding these four terms gives four times the common term.
The six choices of pair account for all \(24\) permutations.

The three- and four-photon examples suggest first choosing an unordered
pair and then collecting the mass corrections for the remaining photons.
To our knowledge, the following recursion for these corrections, with
only physical poles in each summand, is new.
Let \(P=\{3,\ldots,N+2\}\) be the set of \(N\ge2\) positive-helicity
photons. We conjecture
\begin{equation}\label{eq:general-terminal}
 \M^{\phys}_{+^N}=
 \frac{m(\sqrt2 e)^N\ang{\mathbf1\mathbf2}}{\prod_{i\in P}\tau_{1i}}
 \sum_{\{a,b\}\subset P} [ab]^2\,
 \frac{\displaystyle\prod_{i\in S}[i12i]-m^2 F(S)}
      {\displaystyle\prod_{i\in S}\tau_{2i}},
 \qquad S=P\setminus\{a,b\}.
\end{equation}
The sum is over unordered pairs. The empty product is one.
\(F(S)=0\) for zero or one remaining photon. For two or more it satisfies
\begin{align}
 \bigg[\Big(p_2+\sum_{i\in S}p_i\Big)^2-m^2\bigg]F(S)
 ={}&\sum_{\{i,j\}\subset S}[ij]^2
 \bigg(\tau_{1i}\tau_{1j}\!\!\prod_{k\in S\setminus\{i,j\}}\!\![k12k]
       -m^2\tau_{2i}\tau_{2j}F(S\setminus\{i,j\})\bigg)\nonumber\\
 &+\sum_{i\in S}\tau_{2i}F(S\setminus\{i\})
                   \sum_{j\in P\setminus S}[ij]\langle j1i].
 \label{eq:physical-recursion}
\end{align}
The recurrence combines emissions along the off-shell electron line.
For five photons, we checked the amplitude against products of lower-point
amplitudes on all 30 physical poles, then grouped its 100 terms by photon
permutations.
The three groups contain 10, 30 and 60 distinct terms, respectively.
We find

\begin{equation}\label{eq:seven-plus-physical}
\begin{aligned}
\M_{+++++}^{\phys}
={}&m(\sqrt{2}e)^5\ang{\mathbf1\mathbf2}
\sum_{S_5}\frac{[34]^2}{12\,\tau_{17}\tau_{13}\tau_{14}\tau_{25}\tau_{26}}
\bigg[\frac{[5125][6126][7127]}{\tau_{15}\tau_{16}\tau_{27}}\\
&\hspace{26mm}
-\frac{3m^2[56]^2}{\tau_{134}}
 \left(\frac{[7127]}{\tau_{27}}
       +\frac{2[73][713\rangle}{\tau_{256}}\right)\bigg].
\end{aligned}
\end{equation}
The 12 in the denominator is \(2!3!\). Either order of the pair
\(\{3,4\}\) and all six orders of the remaining photons give the same
leading term. In the mass correction a permutation acts on every label.
For example, swapping 6 and 7 takes \([56]^2\) into \([57]^2\),
\(\tau_{256}\) into \(\tau_{257}\), and \([73][713\rangle\) into
\([63][613\rangle\). The three representatives occur 12, 4 and 2 times,
respectively, in the sum over \(5!\) permutations. This accounts for the
relative multiplicities \(1\), \(3\) and \(6\) in Eq.~\eqref{eq:seven-plus-physical}.

For six positive-helicity photons the same recursion gives
\begin{equation}\label{eq:eight-plus-physical}
\begin{aligned}
\M_{++++++}^{\phys}
={}&\frac{m(\sqrt{2}e)^6\ang{\mathbf1\mathbf2}}{48}
\sum_{S_6}\frac{[34]^2}{\tau_{15}\tau_{16}\tau_{17}\tau_{18}}
\bigg\{\frac{[5125][6126][7127][8128]}
              {\tau_{13}\tau_{14}\tau_{25}\tau_{26}\tau_{27}\tau_{28}}\\
&\quad+\frac{6m^2[56]^2}{\tau_{23}\tau_{24}\tau_{156}}
\bigg[-\frac{[7127][8128]}{\tau_{27}\tau_{28}}
       +\frac{m^2[78]^2}{\tau_{234}}\\
&\hspace{32mm}+\frac{4[57][715\rangle}{\tau_{1567}}
   \left(\frac{[8128]}{\tau_{28}}
         -\frac{[8|p_1(p_5+p_6+p_7)|8]}{\tau_{234}}\right)\bigg]\bigg\}.
\end{aligned}
\end{equation}
The first term is repeated \(2!4!=48\) times for each choice of the first
pair. The correction groups the \(\binom{4}{2}=6\) choices of a second
unordered pair among the four remaining photons.

When we allow spurious poles, we use the ordered photon-emission factors
of Eq.~(31) of Ochirov and Skvortsov~\cite{OchirovSkvortsov}. For a
positive-helicity photon \(i\) with angle reference \(a\), the spinor factor
is proportional to \(\langle a|P_{\rm in}|i]/\ang{ai}\), where \(P_{\rm in}\)
is the electron momentum before that emission. Our rearrangement singles
out two photons. They supply the factor \([ab]/(\ang{ab}\tau_{2a})\), and
photon \(a\) supplies the reference for the remaining emissions. Summing over
all permutations \((a,b,i_1,\ldots,i_{N-2})\) of \(P\), we conjecture
\begin{equation}\label{eq:general-reference}
 \M^{\spur}_{+^N}=(-1)^N m(\sqrt2 e)^N\ang{\mathbf1\mathbf2}
 \sum_{(a,b,i_1,\ldots,i_{N-2})}
 \frac{[ab]}{\ang{ab}\tau_{2a}}
 \prod_{r=1}^{N-2}
 \frac{\langle a|(p_1+\sum_{t=1}^{r-1}p_{i_t})|i_r]}
      {\ang{a i_r}\,\tau_{1 i_1\cdots i_r}} .
\end{equation}
For example, at nine points this gives
\begin{equation}\label{eq:nine-seven-positive-ordered}
\M_{+++++++}^{\spur}=-m(\sqrt2e)^7\ang{\mathbf1\mathbf2}
\sum_{S_7}
\frac{[89]\langle813]\langle8(13)4]\langle8(134)5]\langle8(1345)6]\langle8(13456)7]}
 {\ang{89}\ang{83}\ang{84}\ang{85}\ang{86}\ang{87}
  \tau_{28}\tau_{13}\tau_{134}\tau_{1345}\tau_{13456}\tau_{134567}} .
\end{equation}
In Eq.~\eqref{eq:general-reference} the reference brackets are explicit and
their poles cancel in the permutation sum. A separate expression for the
same QED amplitude follows by summing the color-ordered quark amplitude,
Eq.~(4.1) of Ref.~\cite{Ochirov}, over all photon orders. We compared this sum with the two stored equal-helicity amplitudes for
\(N=2,\ldots,6\) at 100,000 phase-space points per multiplicity. At each
point we took the largest absolute difference among the four fermion-spin
assignments and divided by the largest amplitude modulus among those
assignments. The largest relative difference was $2.66\times10^{-9}$.
Section~\ref{sec:precision} gives the comparison with MadGraph.

\subsection{One negative-helicity photon}

Changing one helicity introduces a second massive-spin structure. For
\(3^+,4^+,5^-\), the two positive photons enter symmetrically,
\begin{equation}
\begin{aligned}
\M^{\phys}_{++-}
={}&\frac{2\sqrt2 e^3}{m\tau_{13}\tau_{14}\tau_{15}}
\bigg\{\frac{m^2[34]^2}{\tau_{25}}
 \Big[(\tau_{15}+\tau_{25})\ang{\mathbf15}\ang{\mathbf25}
      +\ang{\mathbf1\mathbf2}\ang{5125}\Big]\\
&+\sum_{(i,j)\in\{(3,4),(4,3)\}}
 \frac{\langle51j][i12i]}{\tau_{2i}}
 \Big[\ang{\mathbf1\mathbf2}\langle51j]
       -[j5]\ang{\mathbf15}\ang{\mathbf25}\Big]\bigg\}.
\label{cat:five-mixed-physical}
\end{aligned}
\end{equation}
Model 5 gives the corresponding expression with spurious poles. The
mixed-helicity result can also be compared with Eq.~(4.9) of Ref.~\cite{DasZeng}.

At six points a cyclic sum still fits on a few lines. For \(3^+,4^+,5^+,6^-\),
take \((i,j,k)=(3,4,5),(4,5,3),(5,3,4)\). We find
\begin{equation}\label{eq:six-pppm-physical}
\begin{aligned}
\M^{\phys}_{+++-}=4e^4\!\sum_{\rm cyc(i,j,k)}\!\bigg\{&
 \frac{\langle61i]\big([i6]\ang{\mathbf16}\ang{\mathbf26}
        -\ang{\mathbf1\mathbf2}\langle61i]\big)}
      {\tau_{1i}\tau_{16}\tau_{2j}\tau_{2k}}
 \left(\frac{m[jk]^2}{\tau_{1i6}}
       -\frac{[j12j][k12k]}{m\tau_{1j}\tau_{1k}}\right)\\
 &-\frac{m[jk]^2\langle62i]\big([i6]\ang{\mathbf16}\ang{\mathbf26}
        +\ang{\mathbf1\mathbf2}\langle62i]\big)}
        {\tau_{1j}\tau_{1k}\tau_{2i}\tau_{26}\tau_{1jk}}\\
 &+\frac{m[jk]^2[i12i]\big((\tau_{16}+\tau_{26})\ang{\mathbf16}\ang{\mathbf26}
             +\ang{\mathbf1\mathbf2}\ang{6126}\big)}
       {\tau_{13}\tau_{14}\tau_{15}\tau_{16}\tau_{2i}\tau_{26}}\bigg\}.
\end{aligned}
\end{equation}
Each term contains only physical electron poles.

\section{Identical Electron--Positron Pairs}\label{sec:identical-pairs}

For \(1_e,2_E,3_E,4_e\), either positron can be paired with electron 1.
With \(P_{ij}\) interchanging the labels \(i,j\) throughout the expression
to its right, the four-fermion amplitude is
\begin{equation}
\M(1_e,2_E,3_E,4_e)
=-2e^2(1-P_{23})\,
\frac{\langle\mathbf2\mathbf4\rangle[\mathbf1\mathbf3]
     +\langle\mathbf2\mathbf3\rangle[\mathbf1\mathbf4]
     +\langle\mathbf1\mathbf4\rangle[\mathbf2\mathbf3]
     +\langle\mathbf1\mathbf3\rangle[\mathbf2\mathbf4]}{s_{12}} .
\label{cat:four-fermion}
\end{equation}
The exchange produces the second photon pole \(s_{13}\) with the Fermi
minus sign. This agrees with the identical-electron QED result obtained
by exchanging the positrons in Ref.~\cite{Challenges} and with the
photon-exchange part of Eq.~(13) of Ref.~\cite{CSMFourPoint}. Adding a
positive-helicity photon gives
\begin{equation}\label{cat:five-four-fermion}
\begin{aligned}
\M={}&2\sqrt{2}\,e^3(1-P_{23})(1+P_{14}P_{23})\,
\frac{1}{s_{34}}\bigg\{
 \frac{[5215]}{\tau_{15}\tau_{25}}
 \Big(\langle\mathbf{2}\mathbf{3}\rangle[\mathbf{1}\mathbf{4}]
 +\langle\mathbf{2}\mathbf{4}\rangle[\mathbf{1}\mathbf{3}]
 +\langle\mathbf{1}\mathbf{3}\rangle[\mathbf{2}\mathbf{4}]
 +\langle\mathbf{1}\mathbf{4}\rangle[\mathbf{2}\mathbf{3}]\Big)\\
&\quad+\frac{[\mathbf{1}5]}{\tau_{15}}
 \big([5\mathbf{3}]\langle\mathbf{2}\mathbf{4}\rangle+[5\mathbf{4}]\langle\mathbf{2}\mathbf{3}\rangle\big)
 -\frac{[\mathbf{2}5]}{\tau_{25}}
 \big([5\mathbf{3}]\langle\mathbf{1}\mathbf{4}\rangle+[5\mathbf{4}]\langle\mathbf{1}\mathbf{3}\rangle\big)
 \bigg\}.
\end{aligned}
\end{equation}
Here \(P_{14}P_{23}\) interchanges the emitting and spectator pairs.
The result for distinguishable pairs agrees, after parity and relabeling,
with Eq.~(3.23) of Ref.~\cite{ALTQED}. Antisymmetrizing the equal-mass
result gives the expression above.

\subsection{Three pairs at six points}
With electrons on \(1,3,5\) and positrons on \(2,4,6\), the residue at
\(\tau_{123}=0\) is a product of two four-fermion amplitudes. Choose their
photon poles \(s_{12}\) and \(s_{56}\). Contracting the intermediate spin and
summing the external fermion permutations gives
\begin{equation}\label{eq:six-fermion-cut-sum}
\begin{aligned}
\M={}&-4e^4\!\!\!
\sum_{\substack{\pi\in S_{\{1,3,5\}}\\\sigma\in S_{\{2,4,6\}}}}
\!\!\!\mathrm{sgn}(\pi)\mathrm{sgn}(\sigma)\,\mathcal P_{\pi,\sigma}
\bigg\{\frac{(1+P_{12})(1+P_{56})}{s_{12}s_{56}\tau_{123}}\\
&\quad\times\Big[\langle\mathbf{2}\mathbf{3}\rangle[\mathbf{4}\mathbf{6}]\big(m\langle\mathbf{1}\mathbf{5}\rangle+[\mathbf{1}2\mathbf{5}\rangle\big)
+[\mathbf{1}\mathbf{3}]\langle\mathbf{4}\mathbf{6}\rangle\big(m[\mathbf{2}\mathbf{5}]+[\mathbf{5}1\mathbf{2}\rangle\big)\\
&\hspace{29mm}-[\mathbf{1}3\mathbf{2}\rangle\big(\langle\mathbf{3}\mathbf{5}\rangle[\mathbf{4}\mathbf{6}]+[\mathbf{3}\mathbf{5}]\langle\mathbf{4}\mathbf{6}\rangle\big)
\Big]\bigg\}.
\end{aligned}
\end{equation}
Here \(\pi\) permutes the three electron labels and \(\sigma\) permutes
the three positron labels. The factors \(\mathrm{sgn}(\pi)\) and
\(\mathrm{sgn}(\sigma)\) supply the Fermi signs. The operator
\(\mathcal P_{\pi,\sigma}\) applies both permutations to every leg label
in the expression to its right, including momentum and propagator labels.
For example, the swaps \(\pi=(1\,3)\) and \(\sigma=(4\,6)\) send
\(s_{12}s_{56}\tau_{123}\) to \(s_{23}s_{45}\tau_{123}\).
The inner exchanges \(P_{12}\) and \(P_{56}\) leave the denominator
invariant, so they only need to act on the numerator. The outer sum
generates all nine choices of the intermediate fermion channel.

\subsection{Four pairs at eight points}
Let \(1,3,5,7\) denote the electrons and \(2,4,6,8\) the positrons.
This amplitude illustrates how much the identical-particle sums can shorten
a result even in the absence of photons. There are 1,728 distinct products of
propagators. After the electron and positron permutations, just two fractions
suffice. We find \(\M=T_1+T_2\). In each contribution,
\(\pi\) and \(\sigma\) permute the four electrons and the four positrons
independently. The same relabeling operator \(\mathcal P_{\pi,\sigma}\)
acts on each full fraction and its inner exchanges. The bracket exchange inside
the braces supplies the term with
angle and square spinors interchanged. All endpoints in these two expressions are massive.
\begin{equation}\label{eq:eight-pairs-three-pair-poles}
\begin{aligned}
T_1={}&8e^6\sum_{\pi,\sigma}\!\mathrm{sgn}(\pi)\mathrm{sgn}(\sigma)\,
 \mathcal P_{\pi,\sigma}(1+P_{12})(1+P_{34})(1+P_{56})\\
&\qquad\times\frac{1}{s_{12}s_{34}s_{56}\tau_{127}\tau_{348}}
\bigg\{[\mathbf{2}\mathbf{7}]\Big[
 \langle\mathbf{3}\mathbf{8}\rangle\big(m^2[\mathbf{4}\mathbf{5}]\langle\mathbf{1}\mathbf{6}\rangle
                  +[\mathbf{4}(348)\mathbf{6}\rangle[\mathbf{5}(127)\mathbf{1}\rangle\big)\\
&\hspace{43mm}
 +m[\mathbf{3}\mathbf{8}]\big([\mathbf{5}(348)\mathbf{4}\rangle\langle\mathbf{1}\mathbf{6}\rangle
              +[\mathbf{5}(127)\mathbf{1}\rangle\langle\mathbf{4}\mathbf{6}\rangle\big)\Big]
 +(\langle\,\rangle\leftrightarrow[\,])\bigg\}.
\end{aligned}
\end{equation}
\begin{equation}\label{eq:eight-pairs-four-particle-pole}
\begin{aligned}
T_2={}&4e^6\sum_{\pi,\sigma}\!\mathrm{sgn}(\pi)\mathrm{sgn}(\sigma)\,
 \mathcal P_{\pi,\sigma}(1+P_{12})(1+P_{34})(1-P_{56})(1-P_{78})\\
&\quad\times\frac{1}{s_{12}s_{34}s_{1256}\tau_{125}\tau_{347}}
\bigg\{[\mathbf{2}\mathbf{5}]\Big[
 \langle\mathbf{3}\mathbf{7}\rangle\big( [\mathbf{4}(347)\mathbf{6}\rangle[\mathbf{8}(125)\mathbf{1}\rangle
                   +m[\mathbf{4}(347)\mathbf{1}\rangle[\mathbf{6}\mathbf{8}]\\
&\hspace{44mm}{}-m[\mathbf{4}(125)\mathbf{1}\rangle\langle\mathbf{6}\mathbf{8}\rangle
                   +m^2[\mathbf{4}\mathbf{6}]\langle\mathbf{1}\mathbf{8}\rangle\big)\\
&\hspace{24mm}
 +[\mathbf{3}\mathbf{7}]\big(m[\mathbf{8}(125)\mathbf{1}\rangle\langle\mathbf{4}\mathbf{6}\rangle
             -m^2[\mathbf{6}\mathbf{8}]\langle\mathbf{1}\mathbf{4}\rangle
             +\langle\mathbf{1}(125)(347)\mathbf{4}\rangle\langle\mathbf{6}\mathbf{8}\rangle\\
&\hspace{44mm}{}+m[\mathbf{6}(347)\mathbf{4}\rangle\langle\mathbf{1}\mathbf{8}\rangle\big)\Big]
 +(\langle\,\rangle\leftrightarrow[\,])\bigg\}.
\end{aligned}
\end{equation}
Expanding the exchanges and using
momentum conservation gives the same 110,592 spinor monomials as the constructive
sewing of three four-fermion amplitudes. We checked all 82 physical residues
and compared each stored form with the signed Feynman amplitude in
Table~\ref{tab:contracted-checks}.

\section{Validation and Numerical Results}\label{sec:numerics}

For each pole \(d=P^2-m_{\rm int}^2\), the coefficient
\(\left.d\,\M\right|_{d=0}\) is compared with the product of the two complete lower amplitudes
summed over the intermediate spin. Residues constrain the answer on its
poles. We also check the amplitudes at generic momenta, where a term regular
on a given pole still contributes.
At fixed scattering angles, a monomial with \(r_m\) explicit mass factors
grows at most as \(E^{4-n-r_m}\). Table~\ref{tab:contracted-checks} tests the expressions that a reader retrieves
from \texttt{amps4.mdl} and \texttt{amps5.mdl}. For each stored row we evaluate
its complex amplitude at generic momenta and compare it, before squaring,
with an independent calculation from the QED Feynman rules. We use the
same mass, electric charge, momenta and external spin states in the two
calculations.

\begin{table}[!htb]\centering\small
\begin{tabular}{rrrcc}\toprule
 & & & \multicolumn{2}{c}{Maximum relative difference}\\
\cmidrule(lr){4-5}
Legs & Families & Rows per model & Physical poles only & Spurious poles\\\midrule
4 & 2 & 4 & $1.23\times10^{-12}$ & $1.23\times10^{-12}$\\
5 & 2 & 6 & $1.73\times10^{-11}$ & $2.90\times10^{-10}$\\
6 & 3 & 9 & $5.64\times10^{-11}$ & $4.63\times10^{-9}$\\
7 & 3 & 12 & $7.62\times10^{-11}$ & $2.12\times10^{-9}$\\
8 & 4 & 16 & $3.99\times10^{-10}$ & $2.65\times10^{-9}$\\
9 & 4 & 20 & $6.84\times10^{-10}$ & $6.84\times10^{-10}$\\
\bottomrule\end{tabular}
\caption{Signed comparisons of the stored amplitudes with Feynman diagrams
at 100,000 phase-space points per row. A family has fixed numbers of charged
pairs and photons. Each row fixes the number of photons of each helicity.
For each model we give the largest value of
\( |\M_{\rm model}-\M_{\rm Feynman}|/
\max(|\M_{\rm model}|,|\M_{\rm Feynman}|)\) at the indicated leg count.}%
\label{tab:contracted-checks}\end{table}

\FloatBarrier
Table~\ref{tab:external-checks} compares both stored models with MadGraph~\cite{MadGraph}
and CalcHEP~\cite{CalcHEP} at the same masses and charge.
For MadGraph, we sum over fermion spins at each fixed photon helicity. Testing every
labeled helicity assignment in all 18 families gives 33.3~million comparisons per
model. For CalcHEP, we also sum over photon helicities. Testing the ten families
through seven legs gives one million comparisons per model.

\begin{table}[!htb]\centering\small
\setlength{\tabcolsep}{4.5pt}
\begin{tabular}{@{}rrrcccc@{}}\toprule
& & & \multicolumn{2}{c}{MadGraph} & \multicolumn{2}{c}{CalcHEP}\\
\cmidrule(lr){4-5}\cmidrule(lr){6-7}
Legs & Families & Photon helicities & Physical & Spurious & Physical & Spurious\\\midrule
4 & 2 & 5 & $1.52\times10^{-11}$ & $1.52\times10^{-11}$ & $1.52\times10^{-11}$ & $1.52\times10^{-11}$\\
5 & 2 & 10 & $5.95\times10^{-13}$ & $9.48\times10^{-11}$ & $2.54\times10^{-11}$ & $2.54\times10^{-11}$\\
6 & 3 & 21 & $3.93\times10^{-12}$ & $2.66\times10^{-10}$ & $4.11\times10^{-11}$ & $1.67\times10^{-10}$\\
7 & 3 & 42 & $1.11\times10^{-11}$ & $2.24\times10^{-8}$ & $6.13\times10^{-10}$ & $8.13\times10^{-10}$\\
8 & 4 & 85 & $1.81\times10^{-11}$ & $4.71\times10^{-9}$ & \textendash & \textendash\\
9 & 4 & 170 & $3.48\times10^{-10}$ & $9.96\times10^{-11}$ & \textendash & \textendash\\
\bottomrule\end{tabular}
\caption{Largest relative differences in squared matrix elements at 100,000 phase-space
points per family. The physical-pole-only and spurious-pole columns give
$|R_{\rm model}-R_{\rm ref}|/\max(|R_{\rm model}|,|R_{\rm ref}|)$ maximized over
all families and points at each leg count. For MadGraph the maximum also runs over
the indicated number of labeled photon-helicity assignments. CalcHEP results
cover four through seven legs.}
\label{tab:external-checks}\end{table}

A process with \(k\) electron--positron
pairs in its all-incoming list has one pair in the initial state and \(k-1\)
pairs in the final state. The initial spin average is \(1/4\). For a final
state with \(N\) photons, \(k-1\) identical electrons and \(k-1\) identical
positrons, the symmetry factor is \(1/[N!((k-1)!)^2]\).
We square the modulus at each spin and helicity assignment before summing.

\subsection{Time and code size}

For each process we evaluated the amplitudes stored in the two model files with
optimized, compiled C++ code using SPINAS~\cite{SPINAS}. We timed the complete
sum over fermion spins and photon helicities at the same phase-space points
for both models.

\begin{figure}[!htbp]\centering
\includegraphics[width=.84\linewidth]{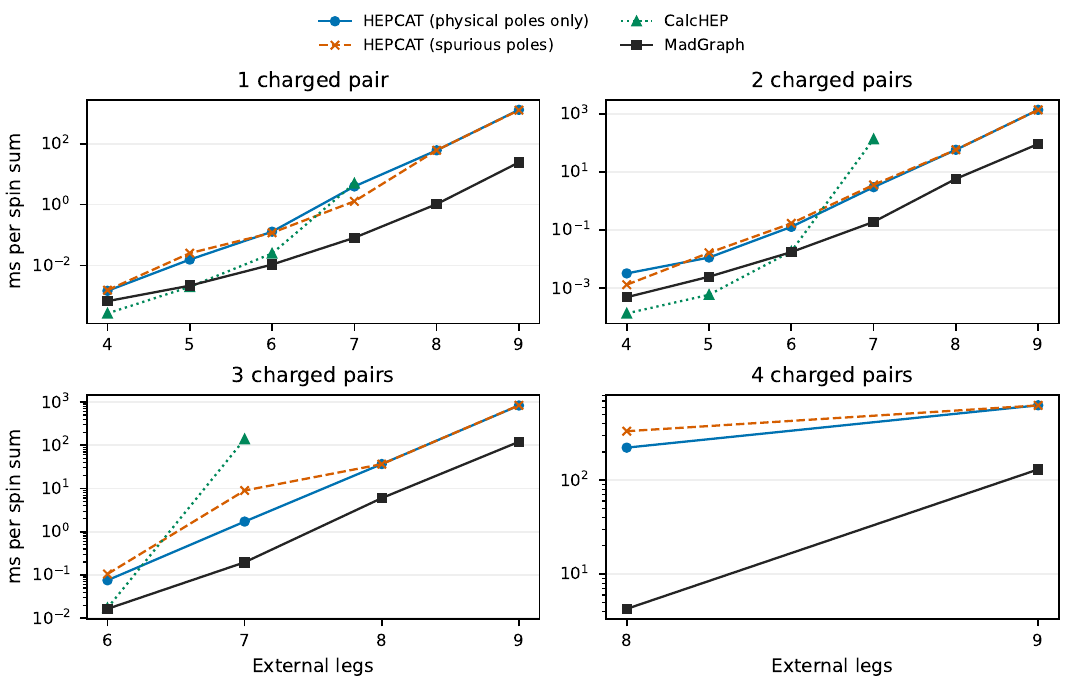}
\caption{Time in milliseconds on an Apple M3 to evaluate the squared amplitude
summed over all fermion spins and photon helicities at one phase-space point.
Each panel fixes the number of electron--positron pairs. The HEPCAT curves
use the physical-pole-only (model~4) and spurious-pole (model~5) expressions.
MadGraph uses MadEvent's default helicity recycling to evaluate the complete
spin sum in one call. For HEPCAT/SPINAS and MadGraph, we report medians over 24 points for all
families through seven legs and for one pair and six photons. For the
remaining eight- and nine-leg families, only two points were timed, so
those medians are indicative. These timings include construction of the
external spinors or wavefunctions. For CalcHEP we average over 24 points
per run and report the median of three runs for each family through seven
legs. All timings exclude compilation, process setup and phase-space
generation.}\label{fig:contracted-times}
\end{figure}

Figure~\ref{fig:contracted-times} shows
how the time for a complete spin sum grows as photons are added. At seven
legs, the spurious-pole form takes 1.29~ms for one charged pair and five
photons, compared with 3.96~ms for the physical-pole-only form. With three
charged pairs and one photon, the physical-pole-only form is faster,
taking 1.72~ms compared with 8.98~ms. For one pair and six photons, the two
forms take about 61~ms each, compared with 1.04~ms for MadGraph. At nine legs the two pole forms give similar times within each
family. The medians range from 0.63 to 1.35~s across the four families,
with two phase-space points per family.

\begin{figure}[!htbp]\centering
\includegraphics[width=.96\linewidth]{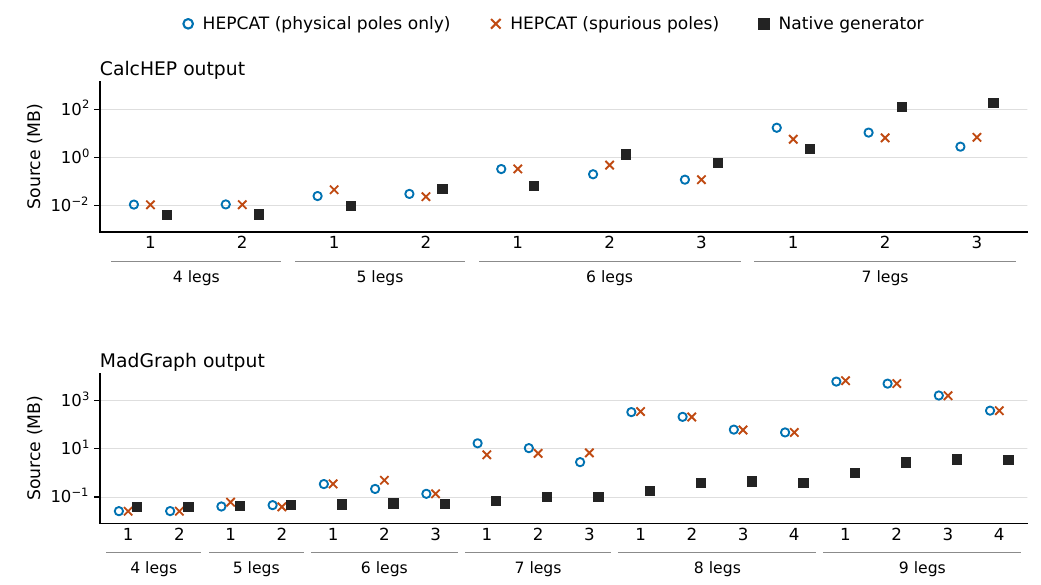}
\caption{Process-specific matrix-element source in decimal MB. The upper panel
compares HEPCAT's standard optimized CalcHEP exports with native CalcHEP
output for four through seven legs. The lower panel compares its MadEvent
exports with native MadGraph output for four through nine legs. For each
target, the two HEPCAT series use the stored physical-pole-only (model~4)
and spurious-pole (model~5) expressions. The horizontal labels within each
leg count give the number of electron--positron pairs. Source sizes exclude
shared libraries and Monte Carlo integration code.}\label{fig:source-bytes}
\end{figure}

Figure~\ref{fig:source-bytes} compares the
size of the matrix-element source produced for each target. For HEPCAT we
count the amplitude code and process-specific interface written by the
standard optimized export to CalcHEP or MadEvent. For native CalcHEP we count the generated C source for the squared
amplitude. For native MadGraph we count the MadEvent matrix-element source,
its helicity-recycling template and the generated helicity routines.
At seven legs with three charged pairs and one photon, the HEPCAT exports
are about 2.8~MB for the physical-pole-only form and 6.8~MB for the
spurious-pole form on either target. The corresponding native outputs are
184~MB for CalcHEP and 0.098~MB for MadGraph.

\FloatBarrier

\subsection{Precision near spurious poles}\label{sec:precision}
We compared the spin-summed rates for the all-positive-helicity rows of each
model with MadGraph at 100,000 points for each of two through seven photons,
using \(m=1\) GeV and \(e=1/3\). The largest relative differences were
$7.20\times10^{-12}$ and $3.97\times10^{-9}$ for the physical-pole-only and spurious-pole
forms, respectively.

To examine the cancellation at a spurious pole, we evaluated the
\(e^-e^+\gamma^+\gamma^+\gamma^+\) amplitude at \(\sqrt{s}=10\) GeV using
the physical-pole-only expression from model~4 and the spurious-pole
expression from model~5.
We varied the opening angle \(\theta\) between photons 3 and 4 while conserving
four-momentum and keeping all external particles on shell. As the photons
approach each other, the bracket \(\langle34\rangle\) in the denominators of
model 5 becomes small. The physical propagators stay away from their poles.
At \(\tan(\theta/2)=10^{-10}\) the massive-spin sums from models 4 and 5
differed from MadGraph by $7.32\times10^{-16}$ and $2.23\times10^{-6}$ in double precision.
Retaining the higher-precision spinors and evaluating the spurious-pole
expression at that precision reduced its discrepancy with the double-precision MadGraph rate to
$1.96\times10^{-16}$.

\FloatBarrier
\section{Conclusions}
We constructed the tree amplitudes of massive QED with one electron species
from four through nine points, keeping the massive spin indices explicit.
The two HEPCAT model files give the amplitudes for every charged-pair
multiplicity and photon helicity, including those too long to print here.
The signed checks with an independent Feynman calculation test the amplitudes
away from their poles. The CalcHEP and MadGraph comparisons independently test the squared
matrix elements that enter cross-section calculations.

For a single pair with positive-helicity photons, we give two representations
of the known all-multiplicity amplitude. The physical-pole-only recursion
collects the mass corrections by photon subsets. The spurious-pole form
uses a pair of external photons to write the ordered-emission product in
spinor brackets. The MadGraph comparison of the stored equal-helicity amplitudes extends through seven photons. An
analytic proof that either conjectured formula gives the amplitude for
arbitrary photon multiplicity is still open. Appendix~\ref{app:five-point-equality}
proves the equality of the two forms for three photons.

The relative cost of the two pole forms depends on the process. The
measurements in Figs.~\ref{fig:contracted-times} and \ref{fig:source-bytes}
give the time for the complete spin sum and the size of the
process-specific source exported to CalcHEP and MadGraph. The three-photon example shows how
cancellation near a spurious pole can require higher numerical precision
even when the physical amplitude is smooth.

\section*{Acknowledgments}
This work was supported in part by the National Science Foundation under
Grant No.~PHY-2411482. We thank Zhen Liu and his collaborators Zong-En Chen
and Ishmam Mahbub for helpful discussions during NC's visit and
in subsequent email correspondence, and for sharing a draft of their paper
before publication. We made extensive use of OpenAI Codex, beginning with GPT-6.
Astra 6.2 in particular allowed us to carry our calculations significantly
further than we anticipated.

\FloatBarrier
\appendix
\section{Equality of the Two Five-Point Forms}\label{app:five-point-equality}

The two amplitudes share the factor \(2\sqrt2e^3m\ang{\mathbf1\mathbf2}\).
We compare the remaining factors. Eliminating
\(p_2=-p_1-p_3-p_4-p_5\) and using the external mass shells gives
\begin{align*}
 \tau_{1i} &= \langle i1i], &
 \tau_{2i} &= -\tau_{1i}+\sum_{j\ne i}\ang{ij}[ij],\\
 [i12i] &= \sum_{j\ne i}[ij]\langle j1i], &
 \tau_{13}+\tau_{14}+\tau_{15} &= \sum_{i<j}\ang{ij}[ij].
\end{align*}
The sums are over the photon labels \(3,4,5\). The last line on the right
uses \((p_1+p_3+p_4+p_5)^2=p_1^2\).
For each cyclic order \((i,j,k)=(3,4,5),(4,5,3),(5,3,4)\), group the two
spurious-pole terms that contain \(1/\tau_{2i}\) and subtract the
physical-pole term with the same denominator. The difference, after
removing the common factor, is
\begin{equation}\label{eq:five-point-difference}
 -\frac{1}{\tau_{13}\tau_{14}\tau_{15}}
 \sum_{\rm cyc(i,j,k)}\frac{1}{\tau_{2i}}
 \left\{
 \frac{\tau_{1i}\big(\tau_{1j}[ij]\langle i1k]
                  +\tau_{1k}[ik]\langle i1j]\big)}
      {\ang{ij}\ang{ik}}
    +[jk]^2\sum_{\ell\ne i}[i\ell]\langle\ell1i]
 \right\}.
\end{equation}

When \(\ang{34}\ne 0\), \(|3\rangle\) and \(|4\rangle\) are a basis
of the two-dimensional complex angle-spinor space. Thus
\[
 |5\rangle=\alpha|3\rangle+\beta|4\rangle,\qquad
 \alpha=\frac{\ang{54}}{\ang{34}},\quad
 \beta=\frac{\ang{35}}{\ang{34}}.
\]
For each photon we may rescale its angle spinor by a nonzero complex
number and its square spinor by the inverse. The product
\(p_i=|i\rangle[i|\) is unchanged. The two expressions whose difference is given in
Eq.~\eqref{eq:five-point-difference} have the same helicity weight on each photon, so rescaling leg \(i\) by \(z_i\) multiplies both
by \(z_i^{-2}\). Their difference acquires the same nonzero factor.
Thus, if the difference vanishes for the rescaled spinors, it also vanishes
for the original spinors.
At generic kinematics, \(\alpha\) and \(\beta\) are both nonzero.
Rescale the angle spinors of legs \(3,4,5\) by
\(\lambda\alpha,\lambda\beta,\lambda\), respectively, choosing
\(\lambda\) so that \(\lambda^2\alpha\beta\ang{34}=1\) in the original
spinors. In the resulting spinors \(|5\rangle=|3\rangle+|4\rangle\)
and \(\ang{34}=\ang{35}=1\), \(\ang{45}=-1\).
Write \(|5]=u|3]+v|4]\) in the square-spinor basis, so that
\([35]=v[34]\) and \([45]=-u[34]\). Both \(u\) and \(v\) remain symbolic.

Bilinearity gives
\(\tau_{15}=u(\tau_{13}+\langle413])+v(\langle314]+\tau_{14})\).
To see how the equal-mass condition fixes the sum of the three \(\tau_{1i}\),
square \(p_2=-(p_1+p_3+p_4+p_5)\). The terms \(p_2^2\) and \(p_1^2\)
cancel because both equal \(m^2\). The photons are massless, so the
remaining terms are the three \(\tau_{1i}=2p_1\cdot p_i\) and the three
photon-pair scalar products. Using
\(2p_i\cdot p_j=\ang{ij}[ji]=-\ang{ij}[ij]\), we find
\begin{align*}
 \tau_{13}+\tau_{14}+\tau_{15}
   &=-2(p_3\cdot p_4+p_3\cdot p_5+p_4\cdot p_5)\\
   &=\ang{34}[34]+\ang{35}[35]+\ang{45}[45]\\
   &=(1)[34]+(1)\bigl(v[34]\bigr)+(-1)\bigl(-u[34]\bigr)
     =(1+u+v)[34].
\end{align*}
Substituting in the three cyclic summands, including \(1/\tau_{2i}\),
and dividing each by the common factor \([34]\) gives
\begin{align*}
 i=3:\quad&
 (\tau_{13}-u[34])v\langle314]
 +u[34](\tau_{13}+\tau_{15})-u\tau_{14}(\tau_{13}+v[34]),\\
 i=4:\quad&
 (\tau_{14}-v[34])v\langle314]
 +u\tau_{14}(\tau_{13}+v[34])-(1+v)\tau_{14}\tau_{15},\\
 i=5:\quad&
 (\tau_{15}-[34])v\langle314]
 +(1+v)\tau_{14}\tau_{15}-u[34](\tau_{13}+\tau_{15}).
\end{align*}
The last two terms on each line cancel against terms on the other lines.
The sum of the terms proportional to \(v\langle314]\) vanishes by
\(\tau_{13}+\tau_{14}+\tau_{15}=(1+u+v)[34]\). This proves the
identity at generic kinematics, and hence as a rational identity wherever
the amplitudes are defined.

\end{document}